\documentclass[10pt,conference]{IEEEtran}
\IEEEoverridecommandlockouts
\usepackage{cite}
\usepackage{amsmath,amssymb,amsfonts}
\usepackage{algorithm}
\usepackage{algorithmic}
\usepackage{graphicx}
\usepackage{textcomp}
\usepackage{xcolor}
\usepackage{multirow}
\usepackage{array}
\usepackage{booktabs}
\usepackage{tabularx}

\begin{document}

\title{Reliability-Map-Guided Cooperative UAV Control in Secondary-Disaster-Affected Environments}

\author{\IEEEauthorblockN{Ying Han\IEEEauthorrefmark{2}, Zhuohui Yao\IEEEauthorrefmark{2}, Wenchi Cheng\IEEEauthorrefmark{2}, Liping Liang\IEEEauthorrefmark{2},  Tao Zhang\IEEEauthorrefmark{2}}
\IEEEauthorblockA{\IEEEauthorrefmark{2}State Key Laboratory of Integrated Services Networks Xidian University, Xi’an, China\\
E-mail: \emph{23011210801@stu.xidian.edu.cn}, \emph{yaozhuohui@xidian.edu.cn}, \emph{wccheng@xidian.edu.cn}, \\
\emph{liangliping@xidian.edu.cn}, \emph{zhangtao02@xidian.edu.cn}
}}

\maketitle

\begin{abstract}
Cooperative unmanned aerial vehicles (UAVs) are widely recognized as an effective solution for rapidly restoring connectivity. 
However, secondary disasters may induce rapidly varying and spatially heterogeneous channel conditions. In such environments, 
links with similar geometric conditions may exhibit substantially different reliability due to composite fading and irregular 
shadowing, which fundamentally limits geometry- and rate-based control strategies. To address this challenge, we first characterize 
the link reliability using outage probability derived from Fisher-Snedecor $F$ composite fading, and define a low-outage reliability 
event that captures service feasibility. We then establish a probabilistic mapping between reliability states and observable 
channel features, enabling Bayesian inference of link reliability without full channel reconstruction. This formulation reveals 
that UAV motion control not only affects instantaneous communication performance, but also shapes the quality of reliability 
inference through spatially dependent observations. Building on this insight, we formulate a cooperative multi-UAV control 
problem that jointly optimizes reliability-aware service provisioning and uncertainty-aware exploration, and cast it as a 
decentralized partially observable Markov decision process. An uncertainty-adaptive multi-agent proximal policy optimization
(UA-MAPPO) solution is employed to balance reliability learning and service exploitation. Simulation results demonstrate 
that the proposed method outperforms link-state estimation accuracy and reliable effective throughput over representative baselines.
\end{abstract}


\section{Introduction}
\IEEEPARstart{I}{n} recent years, the increasing occurrence of natural disasters and urban emergencies has repeatedly revealed 
the vulnerability of terrestrial communication infrastructure. When base stations or backhaul links become damaged, overloaded, 
or temporarily unavailable, rapidly restoring wireless connectivity is essential for rescue coordination and emergency response 
\cite{LopezVillegas2026EmergencySLR,Barhoumi2025THzPostDisaster}. With their rapid deployment capability and 
high mobility, unmanned aerial vehicles (UAVs) have become an effective platform for temporary wireless service in such disrupted environments 
\cite{Yao2022Rise,Qiu2025SecureMultiUAV}.

However, beyond the initial infrastructure failure, secondary disasters may further reshape the surrounding environment, 
resulting in spatially heterogeneous and time-varying air-to-ground channel conditions. Existing studies have extensively 
investigated UAV-assisted emergency and aerial communications in terms of deployment, trajectory design, and radio resource 
management, as reviewed in recent surveys and tutorials \cite{Kurunathan2024MLSUAV,Bonilla2024RoboticsWireless}. Representative 
works include stochastic-geometry-based modeling for post-disaster UAV-aided cellular networks \cite{Matracia2023PostDisaster}, 
blockage-aware trajectory design and resource allocation for multi-UAV communications \cite{Yi2024BlockageAware}, meta-DRL-based 
trajectory planning and radio resource management \cite{Spampinato2024MetaDRL}, and learned air-to-ground channel characterization \cite{Giuliani2024SpatialA2G}. 
Nevertheless, many existing approaches still rely on statistical, blockage-aware, or pre-specified channel models, which are less suitable 
when link conditions evolve during operation and must be inferred online. Under such circumstances, links with similar geometric 
conditions or estimated rates may exhibit different outage-probability-indicated reliability, so decisions based solely on 
distance, estimated rate, or simplified propagation assumptions can be misleading.

\begin{figure}[htbp]
\centerline{\includegraphics[width=\linewidth]{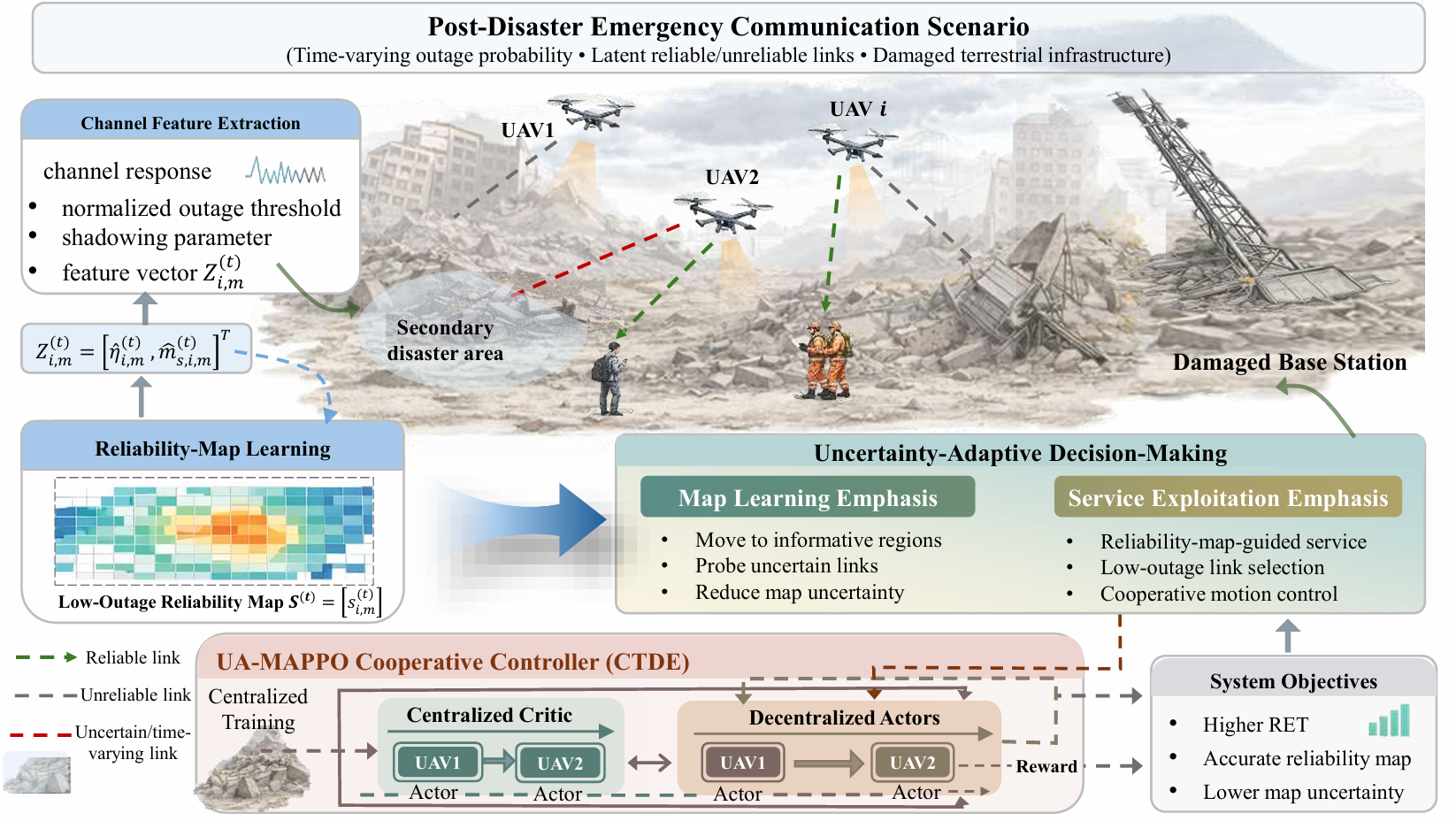}}
\caption{Reliability-map-guided cooperative UAV control framework.}
\label{fig:framework_overview}
\end{figure}

Motivated by this observation, we focus on learning a reliability map rather than reconstructing the full propagation environment. 
As illustrated in Fig.~\ref{fig:framework_overview}, we propose a reliability-map-guided cooperative UAV control framework with 
online reliability-map learning. Each UAV probes the candidate links, extracts channel features from the returned responses, 
and updates a reliable map that captures the estimated low-outage reliability. The learned map is then exploited to 
support reliability-aware service formation and cooperative UAV motion control for improving reliable effective throughput (RET). 
Since UAV motion affects both the current communication geometry and the quality of future channel observations for reliability-map 
learning, while the true low outage conditions of UAV-user links remain unobservable during execution, the resulting problem is 
reformulated as a decentralized partially observable Markov decision process (Dec-POMDP). To address the mismatch between 
early-stage map inaccuracy and service-oriented control, we further develop an uncertainty-adaptive multi-agent proximal policy 
optimization (UA-MAPPO) method under centralized training and decentralized execution, which first enhances reliability-map 
learning and then exploits the learned map for reliable service.

The remainder of this paper is organized as follows. Section~II presents the system model and formulates the cooperative control 
problem. Section~III reformulates the problem as a Dec-POMDP and develops the proposed UA-MAPPO solution. Section~IV provides 
simulation results and performance analysis. Finally, Section~V concludes the paper.

\section{System Model and Problem Formulation}

\begin{figure}[htbp]
\centerline{\includegraphics[width=\linewidth]{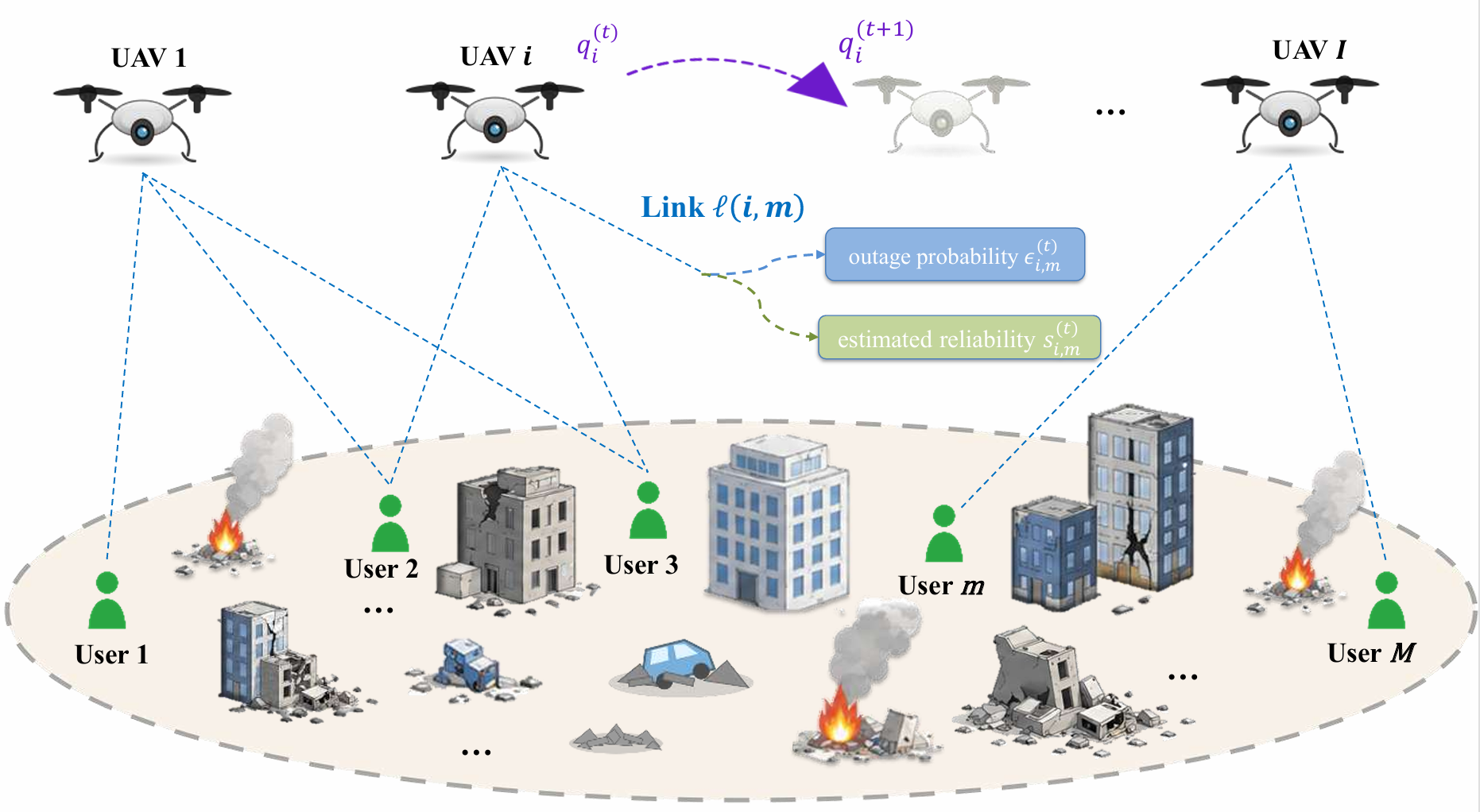}}
\caption{System Model.}
\label{fig:system_model}
\end{figure}

As shown in Fig.~\ref{fig:system_model}, we consider a post-disaster multi-UAV emergency communication scenario, where multiple 
UAVs are deployed to provide temporary wireless service for ground users in a damaged area. Time is slotted over a finite service horizon. 
Let $\mathcal I=\{1,\ldots,i,\ldots,I\}$, $\mathcal M=\{1,\ldots,m,\ldots,M\}$, and $\mathcal T=\{0,\ldots,t,\ldots,T-1\}$ 
denote the sets of UAVs, users, and time slots, respectively. To focus on the interplay between link-state learning and 
service-oriented control, each UAV is assumed to operate at a fixed altitude $H$.

Let $\mathbb{R}^2$ denote the two-dimensional Euclidean space. 
For UAV $i\in\mathcal I$, let $q_i^{(t)}=\big(x_i^{(t)},y_i^{(t)}\big)\in\mathbb{R}^2$ and $v_i^{(t)}=\big(v_{x,i}^{(t)},v_{y,i}^{(t)}\big)\in\mathbb{R}^2$ denote its horizontal position and horizontal velocity at the $t$-th slot, respectively. 
The UAV motion then evolves as
\begin{equation}
q_i^{(t+1)} = q_i^{(t)} + v_i^{(t)}\Delta t,
\label{eq:uav_motion}
\end{equation}
where $\Delta t$ is the slot duration.

The feasible horizontal flight region is defined as $\mathcal D=[x_{\min},x_{\max}]\times [y_{\min},y_{\max}]$, and the UAV 
trajectory is required to remain within this region, namely,
\begin{equation}
q_i^{(t)}\in\mathcal D,\qquad \forall i\in\mathcal I,\ \forall t\in\mathcal T.
\label{eq:region_constraint}
\end{equation}
Moreover, let $V_{\max}$ denote the maximum allowable flight speed of each UAV. Then, the velocity of UAV $i$ satisfies
\begin{equation}
\|v_i^{(t)}\|_2 \le V_{\max},\qquad \forall i\in\mathcal I,\ \forall t\in\mathcal T.
\label{eq:max_speed}
\end{equation}

For user $m\in\mathcal M$, let $w_m\in\mathbb{R}^2$ denote its horizontal position. 
Accordingly, the three-dimensional distance between UAV $i$ and user $m$ in the $t$-th slot is given by
\begin{equation}
d_{i,m}^{(t)}=\sqrt{\|q_i^{(t)}-w_m\|_2^2+H^2}.
\label{eq:distance}
\end{equation}

Let $E_i^{(t)}$ denote the residual energy of UAV $i$ in the $t$-th slot. 
The energy evolution is modeled as
\begin{equation}
E_i^{(t+1)} = E_i^{(t)} - e_{i,\mathrm{mob}}^{(t)},
\label{eq:energy_dynamics}
\end{equation}
where
\begin{equation}
e_{i,\mathrm{mob}}^{(t)}=\left(P_0 + C_v \|v_i^{(t)}\|_2 + P_{\mathrm{tx}}\right)\Delta t .
\label{eq:energy_cost}
\end{equation}
Here, $e_{i,\mathrm{mob}}^{(t)}$ denotes the slot-wise energy consumption of UAV $i$, $P_0$ denotes the basic propulsion power, 
$C_v$ is the velocity-related coefficient, and $P_{\mathrm{tx}}$ denotes the transmit power. 

The set of candidate UAV-user links in the $t$-th slot is denoted by $\mathcal L^{(t)}=\mathcal I\times\mathcal M$. For each 
candidate link $\ell(i,m)\in\mathcal L^{(t)}$, the channel power gain is modeled as
\begin{equation}
G_{i,m}^{(t)}=\beta_0\left(d_{i,m}^{(t)}\right)^{-\alpha}\xi_{i,m}^{(t)},
\label{eq:channel_gain}
\end{equation}
where $\beta_0$ is the reference channel gain, $\alpha$ is the path-loss exponent, and $\xi_{i,m}^{(t)}$ denotes the composite 
fading power component. Following the Fisher--Snedecor $F$ composite fading model~\cite{Yoo2017FisherSnedecorF}, the composite 
fading power component is modeled as
\begin{equation}
\xi_{i,m}^{(t)}\sim\mathcal F\!\left(m_{\mathrm f},m_{s,i,m}^{(t)}\right),
\label{eq:fisher_snedecor_fading}
\end{equation}
where $m_{\mathrm f}$ denotes the multipath fading parameter and $m_{s,i,m}^{(t)}$ denotes the shadowing parameter, respectively.

For link $\ell(i,m)$, let $\bar{\gamma}_{i,m}^{(t)}$ denote the average SINR before small-scale composite fading. 
Given the minimum service-rate requirement $R_{\min}$, the corresponding SINR threshold is $\gamma_{\mathrm{th}}=2^{R_{\min}/B}-1$. 
Under the Fisher--Snedecor $F$ fading model, the outage probability of link $\ell(i,m)$ is given by
\begin{equation}
\epsilon_{i,m}^{(t)}\!=\!\frac{m_{\mathrm f}^{m_{\mathrm f}-\!1}\gamma_{\mathrm{th}}^{m_{\mathrm f}}{}_2F_1\!\left(\!m_{\mathrm f}\!+\!m_{s,i,m}^{(t)},m_{\mathrm f};
m_{\mathrm f}\!+\!1;\!-\!\frac{m_{\mathrm f}\gamma_{\mathrm{th}}}{m_{s,i,m}^{(t)}\bar{\gamma}_{i,m}^{(t)}}\!\right)\!
}{B\!\left(\!m_{\mathrm f},m_{s,i,m}^{(t)}\!\right)\left(\!m_{s,i,m}^{(t)}\bar{\gamma}_{i,m}^{(t)}\!\right)^{m_{\mathrm f}}}\!,
\label{eq:outage_probability}
\end{equation}
where $B(\cdot,\cdot)$ is the beta function and ${}_2F_1(\cdot)$ is the Gauss hypergeometric function. Since $d_{i,m}^{(t)}$ 
affects $\bar{\gamma}_{i,m}^{(t)}$ through large-scale path loss, UAV motion directly influences $\epsilon_{i,m}^{(t)}$ and the 
resulting link reliability. Given the outage threshold $\epsilon_{\mathrm{out}}$, the low-outage reliable event is defined as
\begin{equation}
\mathcal E_{i,m}^{(t)}=\left\{\epsilon_{i,m}^{(t)}\le\epsilon_{\mathrm{out}}\right\}.
\label{eq:low_outage_event}
\end{equation}
The event $\mathcal E_{i,m}^{(t)}$ is treated as a latent binary reliability state, indicating whether link $\ell(i,m)$ 
can satisfy the minimum service requirement with sufficiently high probability.

During execution, UAV $i$ probes link $\ell(i,m)$ and extracts a low-dimensional channel feature vector from the received 
response $y_{i,m}^{(t)}(\tau)$, given by
\begin{equation}
z_{i,m}^{(t)}=\Psi\!\left(y_{i,m}^{(t)}(\tau)\right)=
\begin{bmatrix}
\hat{\eta}_{i,m}^{(t)}\\\hat m_{s,i,m}^{(t)}\end{bmatrix},
\label{eq:feature_extraction}
\end{equation}
where $\hat{\eta}_{i,m}^{(t)}=\gamma_{\mathrm{th}}/\hat{\bar{\gamma}}_{i,m}^{(t)}$ denotes the estimated normalized outage 
threshold and $\hat m_{s,i,m}^{(t)}$ denotes the estimated shadowing parameter. These two indicators reflect the average 
link quality and shadowing condition in the Fisher--Snedecor $F$ outage model.

To establish a probabilistic linkage between outage-based reliability and observable channel features, we model the conditional 
distribution of $z_{i,m}^{(t)}$ as
\begin{equation}
z_{i,m}^{(t)} \sim
\begin{cases}
p\!\left(z \mid \mathcal E_{i,m}^{(t)}\right), & \text{reliable regime},\\
p\!\left(z \mid \overline{\mathcal E}_{i,m}^{(t)}\right), & \text{unreliable regime}.
\end{cases}
\label{eq:observation_generation}
\end{equation}
Specifically, let $p_{1,i,m}^{(t)}=p(z_{i,m}^{(t)}\mid \mathcal E_{i,m}^{(t)})$ and $p_{0,i,m}^{(t)}=p(z_{i,m}^{(t)}\mid \overline{\mathcal E}_{i,m}^{(t)})$ 
denote the slot-wise likelihoods under the reliable and unreliable states, respectively. These calibrated likelihoods are then 
used for online Bayesian reliability inference.

Let $s_{i,m}^{(t)}\in[0,1]$ denote the estimated low-outage reliability of link $\ell(i,m)$ after incorporating the channel 
observations up to slot $t$. Before online updating, the initial reliability is derived from the outage probability under the 
Fisher--Snedecor $F$ composite fading model as $s_{i,m}^{(0)}=1-\epsilon_{i,m}^{(0)}$, where $\epsilon_{i,m}^{(0)}$ denotes the 
corresponding outage probability. Thus, the estimate is recursively updated as
\begin{equation}
s_{i,m}^{(t)}=\frac{p_{1,i,m}^{(t)}s_{i,m}^{(t-1)}}{p_{1,i,m}^{(t)}s_{i,m}^{(t-1)}+p_{0,i,m}^{(t)}\left(1-s_{i,m}^{(t-1)}\right)}.
\label{eq:bayes_update}
\end{equation}

Collecting the estimated low-outage reliabilities of all UAV-user links in the $t$-th slot yields the reliability map $\mathbf S^{(t)}$.
\begin{equation}
S^{(t)}=
\begin{bmatrix}
s_{1,1}^{(t)} & s_{1,2}^{(t)} & \cdots & s_{1,M}^{(t)}\\
s_{2,1}^{(t)} & s_{2,2}^{(t)} & \cdots & s_{2,M}^{(t)}\\
\vdots & \vdots & \ddots & \vdots\\
s_{I,1}^{(t)} & s_{I,2}^{(t)} & \cdots & s_{I,M}^{(t)}
\end{bmatrix}
\in\mathbb{R}^{I\times M}.
\label{eq:link_state_map}
\end{equation}

To characterize the quality of the learned reliability map, we further quantify the uncertainty associated with each estimated 
low-outage event. For candidate link $\ell(i,m)\in\mathcal L^{(t)}$, the corresponding uncertainty is measured by the binary entropy
\begin{equation}
h_{i,m}^{(t)}=- s_{i,m}^{(t)} \log_2 s_{i,m}^{(t)}-\left(1-s_{i,m}^{(t)}\right)\log_2\left(1-s_{i,m}^{(t)}\right).
\label{eq:binary_entropy}
\end{equation}
Averaging over all candidate UAV-user links yields the overall map uncertainty in the $t$-th slot, given by
\begin{equation}
\bar{\mathcal H}^{(t)}=\frac{1}{IM}\sum_{i\in\mathcal I}\sum_{m\in\mathcal M}\mathcal H_{i,m}^{(t)}.
\label{eq:map_uncertainty}
\end{equation}
Based on this uncertainty measure, the improvement of the reliability map between consecutive slots is quantified by the entropy 
reduction, namely,
\begin{equation}
I_w^{(t)}=\sum_{i\in\mathcal I}\sum_{m\in\mathcal M}\Big(\mathcal H_{i,m}^{(t-1)}-\mathcal H_{i,m}^{(t)}\Big).
\label{eq:map_improvement}
\end{equation}

Based on the learned reliability map, UAVs activate service links according to the estimated low-outage reliabilities, and we 
next characterize the corresponding communication performance. Let $\mathcal A^{(t)}\subseteq\mathcal L^{(t)}$ denote the set 
of activated service links in the $t$-th slot. The activated service-link set satisfies the user-association and UAV-capacity 
constraints
\begin{equation}
\!\left|\!\{i:\ell(i,m)\in\mathcal A^{(t)}\}\!\right|\le 1,\quad
\!\left|\!\{m:\ell(i,m)\in\mathcal A^{(t)}\}\!\right|\le M,
\label{eq:service_constraints}
\end{equation}

For each activated service link $\ell(i,m)\in\mathcal A^{(t)}$, the instantaneous SINR is given by
\begin{equation}
\gamma_{i,m}^{(t)}=\frac{P_{\mathrm{tx}}G_{i,m}^{(t)}}{\sum_{j\in\mathcal I,\,j\neq i}P_{\mathrm{tx}}G_{j,m}^{(t)}+\sigma^2},
\label{eq:instantaneous_sinr}
\end{equation}
where $G_{i,m}^{(t)}$ is the channel power gain and $\sigma^2$ denotes the noise power. 
Accordingly, the achievable transmission rate of link $\ell(i,m)$ in slot $t$ is
\begin{equation}
R_{i,m}^{(t)}=B\log_2\!\left(1+\gamma_{i,m}^{(t)}\right),
\label{eq:rate_definition}
\end{equation}
where $B$ denotes the system bandwidth.

The reliable effective throughput is evaluated according to the true low-outage event and the realized transmission rate. 
Thus, RET in slot $t$ is given by
\begin{equation}
\mathrm{RET}^{(t)}=\sum_{\ell(i,m)\in\mathcal A^{(t)}}\mathbf{1}\!\left\{\mathcal E_{i,m}^{(t)}\right\}R_{i,m}^{(t)}.
\label{eq:ret_definition}
\end{equation}
Based on the above definitions, the considered problem is to optimize a cooperative UAV control policy $\pi$ for improving the 
reliability-map learning and maximizing reliable service performance. Since $I_w^{(t)}$ quantifies the reduction in map uncertainty and 
$\mathrm{RET}^{(t)}$ measures the reliable service throughput, the optimization problem is formulated as
\begin{subequations}
\label{eq:p1}
\begin{align}
\mathbf{P1}:\quad\max_{\pi}\quad &\mathbb E_{\pi}\left[\sum_{t=0}^{T-1}\left(\mathrm{RET}^{(t)}+\lambda_I I_w^{(t)}\right)
\right]
\label{eq:p1_obj}\\
\text{s.t.}\quad & \|v_i^{(t)}\|_2 \le V_{\max}, \qquad \forall i\in\mathcal I,\ \forall t\in\mathcal T,
\label{eq:p1a}\\
& q_i^{(t)} \in \mathcal D, \qquad \forall i\in\mathcal I,\ \forall t\in\mathcal T,
\label{eq:p1b}\\
& E_i^{(t)} \ge E_{\mathrm{safe}}, \qquad \forall i\in\mathcal I,\ \forall t\in\mathcal T.
\label{eq:p1c}
\end{align}
\end{subequations}
In \eqref{eq:p1}, the weighting coefficient $\lambda_I\ge 0$ controls the tradeoff between reliable service performance and 
reliability-map learning. Constraint \eqref{eq:p1a} imposes the UAV speed limit, constraint \eqref{eq:p1b} restricts the UAV 
trajectory to the feasible flight region $\mathcal D$, and constraint \eqref{eq:p1c} enforces the minimum residual-energy 
requirement for safe operation. Here, $E_{\mathrm{safe}}$ denotes the safety energy threshold.

\section{Problem Reformulation and UA-MAPPO Solution}
Problem $\mathbf{P1}$ involves coupled UAV motion control, low-outage reliability evolution, and slot-wise service decisions under partial 
observability, which makes conventional direct optimization intractable. To enable tractable policy design, we reformulate the 
considered problem as a Dec-POMDP.

To cast the considered problem into the Dec-POMDP framework, we first define the global system state in the $t$-th time slot as
\begin{equation}
\!\chi^{(t)}\!=\!\Big(
\!\{q_i^{(t)},E_i^{(t)}\}_{i\in\mathcal I},
\!\{w_m\}_{m\in\mathcal M},
\!\{\epsilon_{i,m}^{(t)}\}_{(i,m)\in\mathcal L^{(t)}},
\!S^{(t)}\Big),
\end{equation}
where $\{q_i^{(t)},E_i^{(t)}\}_{i\in\mathcal I}$ collects the UAV positions and residual energies, $\{w_m\}_{m\in\mathcal M}$ 
denotes the user locations, $\{\epsilon_{i,m}^{(t)}\}_{(i,m)\in\mathcal L^{(t)}}$ represents the true outage probabilities of all 
candidate UAV-user links, and $\mathbf S^{(t)}$ is the current reliability map. The true outage probabilities are included only for 
centralized training and performance evaluation. Under the centralized-training-and-decentralized-execution paradigm, they can 
be used by the centralized critic during training, but are not available to decentralized UAV actors during execution. With this 
definition, the system evolution is determined by the current global state together with the joint UAV actions, and the considered 
cooperative control problem is thus Markovian at the global-state level.

For UAV $i\in\mathcal I$, let $o_i^{(t)}\in\mathcal O_i$ denote its local observation in the $t$-th time slot. During execution, 
each UAV can only rely on locally available information. Accordingly, the local observation is defined as
\begin{equation}
o_i^{(t)}=\Big(q_i^{(t)},E_i^{(t)},\{w_m-q_i^{(t)}\}_{m\in\mathcal M},\{s_{i,m}^{(t)}\}_{m\in\mathcal M}\Big),
\end{equation}
which includes the UAV self-state, the relative geometry to all users, and the estimated low-outage reliabilities. 
Since UAV positions determine the quality of channel observations for reliability inference, the control policy implicitly affects reliability-map learning. 
These quantities provide the local information required for cooperative motion control and reliability-aware service provisioning.

The action space of UAV $i$ is defined as
\begin{equation}
\mathcal U_i=[-1,1]^2,\qquad \forall i\in\mathcal I,
\end{equation}
which specifies a normalized two-dimensional continuous control space. Accordingly, the action of UAV $i$ in the $t$-th time 
slot is defined as a motion-control vector $u_i^{(t)}=\big(u_{x,i}^{(t)},u_{y,i}^{(t)}\big)\in\mathcal U_i$, whose two 
components correspond to the control outputs along the horizontal $x$ and $y$ directions, respectively. The joint action of all 
UAVs is denoted by $\mathbf u^{(t)}=\{u_i^{(t)}\}_{i\in\mathcal I}$.

Based on the above state, observation, and action definitions, the considered problem is represented by the Dec-POMDP tuple
\begin{equation}
\Big(\mathcal I,\,\mathcal X,\,\{\mathcal O_i\}_{i\in\mathcal I},\,\{\mathcal U_i\}_{i\in\mathcal I},\,\mathcal P,\,r,\,\rho\Big),
\end{equation}
where $\mathcal X$ is the global state space, $\mathcal O_i$ and $\mathcal U_i$ are the local observation and action spaces of 
UAV $i$, respectively, $\mathcal P$ is the transition law, $r$ is the reward function, and $\rho\in[0,1)$ is the temporal 
discount factor.

For each candidate link $\ell(i,m)\in\mathcal L^{(t)}$, let $G_{\mathrm{rel}}(d_{i,m}^{(t)})$ and $G_{\mathrm{unrel}}(d_{i,m}^{(t)})$ 
denote the representative effective channel gains under low-outage and high-outage propagation conditions, respectively. Since 
the true low-outage condition is unavailable during execution, the equivalent channel gain is approximated according to the 
estimated low-outage reliability as
\begin{equation}
\hat G_{i,m}^{(t)}=s_{i,m}^{(t)}G_{\mathrm{rel}}(d_{i,m}^{(t)})+\left(1-s_{i,m}^{(t)}\right)G_{\mathrm{unrel}}(d_{i,m}^{(t)}).
\label{eq:equivalent_gain}
\end{equation}
Based on the equivalent channel gain, the estimated SINR is given by
\begin{equation}
\hat{\gamma}_{i,m}^{(t)}=\frac{P_{\mathrm{tx}}\hat G_{i,m}^{(t)}}{\sum_{j\in\mathcal I,\,j\neq i}P_{\mathrm{tx}}\hat G_{j,m}^{(t)}+\sigma^2}.
\label{eq:estimated_sinr}
\end{equation}
Using the same rate model as in Section~II, the estimated achievable rate of link $\ell(i,m)$ is then given by
\begin{equation}
\hat R_{i,m}^{(t)}=B\log_2\!\left(1+\hat{\gamma}_{i,m}^{(t)}\right).
\label{eq:estimated_rate}
\end{equation}
The activated service-link set $\mathcal A^{(t)}$ is sequentially formed under the one-to-one user-association and per-UAV 
service-capacity constraints. Specifically, service formation is guided by the learned reliability map $\mathbf S^{(t)}$ and 
the estimated rate $\hat R_{i,m}^{(t)}$, whereas the final RET is evaluated using the true low-outage event 
$\mathcal E_{i,m}^{(t)}$ and the realized rate $R_{i,m}^{(t)}$ according to \eqref{eq:ret_definition}.

\begin{algorithm}
\caption{UA-MAPPO Training for Reliability-Map-Guided Cooperative UAV Control}
\label{alg:uamappo_training}
\begin{algorithmic}[1]
\REQUIRE Service horizon $T$, number of training episodes $N_{\mathrm{ep}}$, shared actor $\pi_\theta$, centralized critic $V_\phi$
\STATE Initialize actor parameters $\theta$ and critic parameters $\phi$
\FOR{episode $e=1$ to $N_{\mathrm{ep}}$}
    \STATE Reset the environment and initialize $\{q_i^{(0)},E_i^{(0)}\}_{i\in\mathcal I}$, $\{w_m\}_{m\in\mathcal M}$, $\mathbf S^{(0)}$, and $\{\mathcal H_{i,m}^{(0)}\}_{i\in\mathcal I,m\in\mathcal M}$
    \STATE Clear rollout buffer $\mathcal D$
    \FOR{$t=0$ to $T-1$}
        \STATE Construct local observations $\{o_i^{(t)}\}_{i\in\mathcal I}$
        \STATE Sample actions $u_i^{(t)}\sim\pi_\theta(\cdot\mid o_i^{(t)})$, form $\mathbf u^{(t)}=\{u_i^{(t)}\}_{i\in\mathcal I}$, and execute $\mathbf u^{(t)}$
        \STATE Probe candidate links, extract $\{z_{i,m}^{(t)}\}_{(i,m)\in\mathcal L^{(t)}}$, and update the estimated low-outage reliabilities $\{s_{i,m}^{(t)}\}$
        \STATE Aggregate $\{s_{i,m}^{(t)}\}$ into the reliability map $\mathbf S^{(t)}$
        \STATE Compute $\{\mathcal H_{i,m}^{(t)}\}_{i\in\mathcal I,m\in\mathcal M}$, the averaged map uncertainty $\bar{\mathcal H}^{(t)}$, and the uncertainty-reduction term $I_w^{(t)}$
        \STATE Form the service-link set $\mathcal A^{(t)}$ according to the updated reliability map and the slot-wise service constraints
        \STATE Compute $\mathrm{RET}^{(t)}$ based on $\mathcal A^{(t)}$, the true low-outage events, and the realized link rates
        \STATE Compute the uncertainty-adaptive reward $r^{(t)}$ according to \eqref{eq:uncertainty_adaptive_reward}
        \STATE Store $\big(\chi^{(t)},\{o_i^{(t)}\}_{i\in\mathcal I},\mathbf u^{(t)},r^{(t)},\chi^{(t+1)}\big)$ in $\mathcal D$
    \ENDFOR
    \STATE Estimate returns and advantages from $\mathcal D$ using GAE
    \FOR{each PPO update epoch}
        \STATE Update the shared actor $\pi_\theta$ using the clipped PPO objective
        \STATE Update the centralized critic $V_\phi$ by minimizing the value loss
    \ENDFOR
\ENDFOR
\STATE \textbf{return} optimized policy $\pi_\theta$
\end{algorithmic}
\end{algorithm}

In the proposed framework, the role of the reliability map changes with its uncertainty level. 
When the map uncertainty is high, the policy should emphasize reliability-map learning by encouraging informative link probing. 
As the uncertainty decreases, the policy should gradually shift its focus toward reliable service provisioning. 
To avoid a hard stage switch, we design an uncertainty-adaptive reward that continuously balances reliability-map learning and service-oriented exploitation.

Since the binary entropy in \eqref{eq:map_uncertainty} is normalized within $[0,1]$, the averaged map uncertainty $\bar{\mathcal H}^{(t)}$ 
can be directly used as an adaptive weighting factor. The reward in the $t$-th slot is defined as
\begin{equation}
r^{(t)}=\lambda_R\big(1-\bar{\mathcal H}^{(t)}\big)\mathrm{RET}^{(t)}+\lambda_I\bar{\mathcal H}^{(t)} I_w^{(t)}-\lambda_E\sum_{i\in\mathcal I}e_{i,\mathrm{mob}}^{(t)}.
\label{eq:uncertainty_adaptive_reward}
\end{equation}
In \eqref{eq:uncertainty_adaptive_reward}, a larger $\bar{\mathcal H}^{(t)}$ increases the contribution of the entropy-reduction 
term, thereby encouraging informative probing and reducing reliability-map uncertainty. As $\bar{\mathcal H}^{(t)}$ decreases, 
the reward places more emphasis on RET maximization, allowing the learned reliability map to guide service-oriented UAV control. 
The last term penalizes excessive mobility energy consumption.

To solve the above Dec-POMDP, we adopt MAPPO under the centralized-training-and-decentralized-execution paradigm~\cite{Yu2022MAPPO,Schulman2017PPO}. 
All UAVs share the same actor network $\pi_\theta$, which maps the local observation $o_i^{(t)}$ to the motion action $u_i^{(t)}$. 
During training, a centralized critic is used to evaluate the joint state for cooperative policy update. The resulting procedure 
is summarized in Algorithm~\ref{alg:uamappo_training}.

\section{Simulation Results}

\begin{table}[!b] 
\caption{Main Simulation Parameters}
\label{tab:sim_params}
\centering
\scriptsize
\setlength{\tabcolsep}{3pt}
\renewcommand{\arraystretch}{1.03}
\begin{tabularx}{\columnwidth}{@{}>{\raggedright\arraybackslash}X c
                                >{\raggedright\arraybackslash}X c@{}}
\toprule
Parameter & Value & Parameter & Value \\
\midrule
UAVs $I$ & 4 & Users $M$ & 15 \\
Area size $\mathcal D$ & \mbox{$500~\mathrm{m}\times 500~\mathrm{m}$} & Altitude $H$ & \mbox{$100~\mathrm{m}$} \\
Slot duration $\Delta t$ & \mbox{$1~\mathrm{s}$} & Horizon $T$ & 120 \\
Max speed $V_{\max}$ & \mbox{$12~\mathrm{m/s}$} & $E_{\max}/E_{\mathrm{safe}}$ & \mbox{$8000/1000~\mathrm{J}$} \\
Bandwidth $B$ & \mbox{$1~\mathrm{MHz}$} & Noise power $\sigma^2$ & \mbox{$10^{-10}~\mathrm{W}$} \\
Transmit power $P_{\mathrm{tx}}$ & \mbox{$10~\mathrm{W}$} & Minimum rate $R_{\min}$ & \mbox{$1~\mathrm{Mbps}$} \\
Basic power $P_0$ & \mbox{$50~\mathrm{W}$} & Velocity coefficient $C_v$ & 0.12 \\
Outage threshold $\epsilon_{\mathrm{out}}$ & 0.05 & Reward weights $(\lambda_R,\lambda_I,\lambda_E)$ & $(4.2,18.0,0.05)$ \\
\bottomrule
\end{tabularx}
\end{table}

We conduct simulations in a post-disaster multi-UAV emergency communication setting to evaluate the proposed reliability-map-guided control framework. 
The evaluation focuses on whether UAVs can learn the unknown low-outage reliability map through online probing and exploit the learned map to improve reliable service performance. 
The main simulation parameters are listed in Table~\ref{tab:sim_params}. 
All methods are trained under the centralized-training-and-decentralized-execution paradigm and evaluated on the same fixed scene pool. 
To reduce randomness, all reported results are averaged over three independent training seeds, with shaded regions representing the standard deviation.

We compare the proposed UA-MAPPO with three representative baselines. 
Geometry-Rate Control makes service and motion decisions based on geometric rate information without explicitly exploiting the learned reliability map. 
Statistical Link Control uses fixed statistical link reliability and does not perform online reliability-map learning. 
Oracle Map serves as an ideal upper reference by assuming perfect knowledge of the true low-outage events $\mathcal E_{i,m}^{(t)}$. 
The simulations are organized from three aspects: link reliability characterization, reliability-map learning, and task-level RET performance.

For reliability-map evaluation, the Oracle map is obtained from the true low-outage events. 
Accuracy (Acc) is defined as the ratio of correctly identified reliable and unreliable UAV--user links, while mean absolute error (MAE) measures the average deviation between the estimated reliability values and the Oracle labels. 
These two metrics jointly evaluate whether the learned map can recover the reliable-link pattern and provide reliability estimates close to the ground truth.

\begin{figure}[htbp]
\centerline{\includegraphics[width=\linewidth]{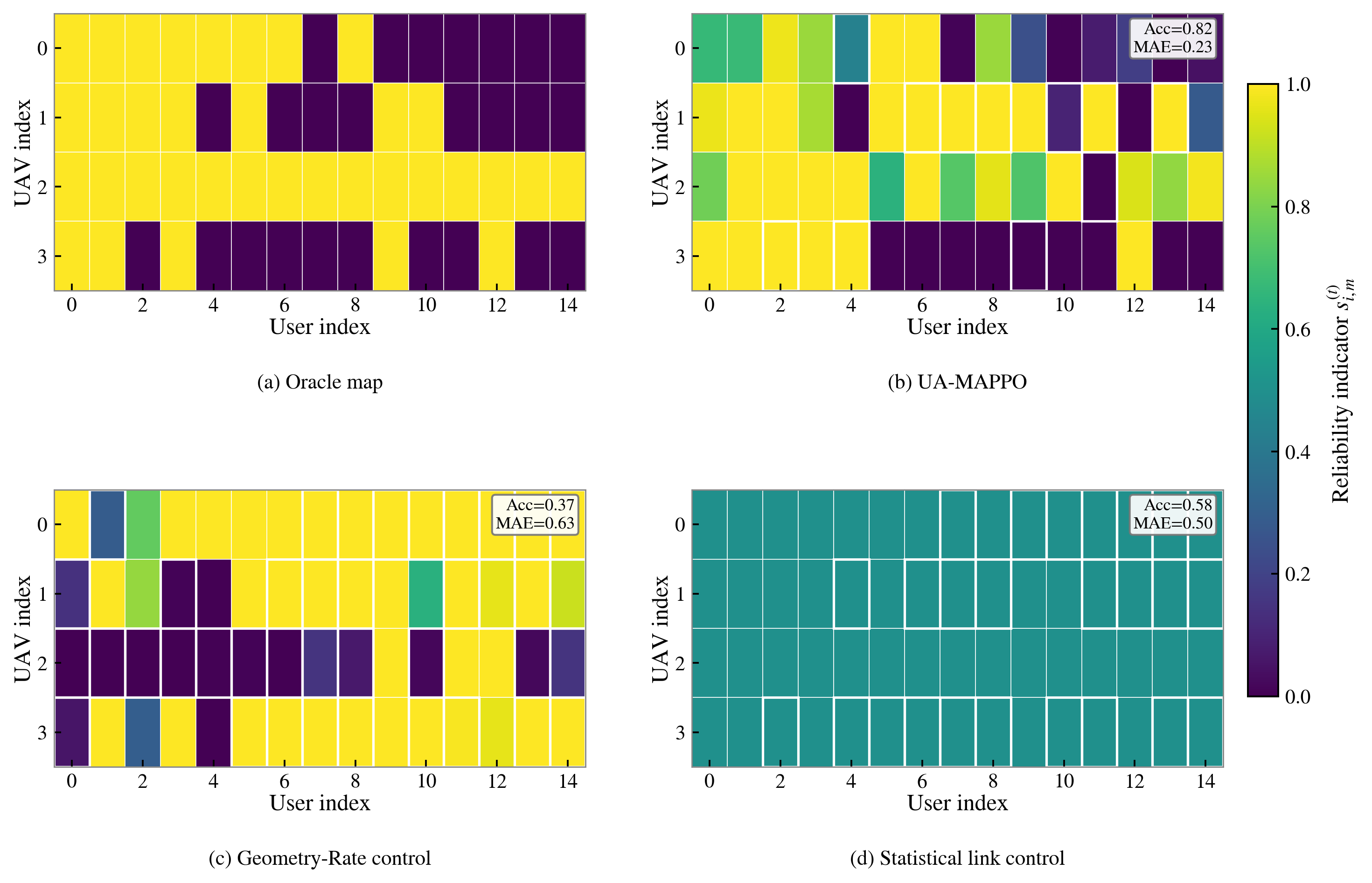}}
\caption{Case study of reliability-map learning.}
\label{fig:case_map_learning}
\end{figure}
Fig.~\ref{fig:case_map_learning} compares the learned reliability maps in a representative evaluation scene. 
Fig.~\ref{fig:case_map_learning}(a) shows the Oracle Map constructed from the true low-outage events, while Figs.~\ref{fig:case_map_learning}(b)--(d) show the maps obtained by UA-MAPPO, Geometry-Rate Control, and Statistical Link Control, respectively. 
The color value represents the estimated low-outage reliability, where a larger value indicates a more reliable link. 
Acc and MAE are used to quantify the consistency between each learned map and the Oracle Map. 
UA-MAPPO achieves the closest match to the Oracle Map, with the highest Acc and the lowest MAE, indicating that it can more accurately infer the spatial reliability pattern from online channel observations.

In contrast, Geometry-Rate Control produces scattered errors because geometry-induced rate estimates cannot fully capture outage-related reliability variations. 
Statistical Link Control yields a nearly uniform map, showing limited discriminability under spatially heterogeneous and time-varying propagation degradation. 
These results demonstrate that online reliability-map learning provides more accurate low-outage reliability estimates for subsequent service formation. 
This is important because the UAV controller cannot directly observe the true outage events during execution; therefore, the learned reliability map serves as an intermediate decision layer that helps distinguish geometrically attractive but outage-prone links from links that are both rate-favorable and reliable.

\begin{figure}[htbp]
\centerline{\includegraphics[width=\linewidth]{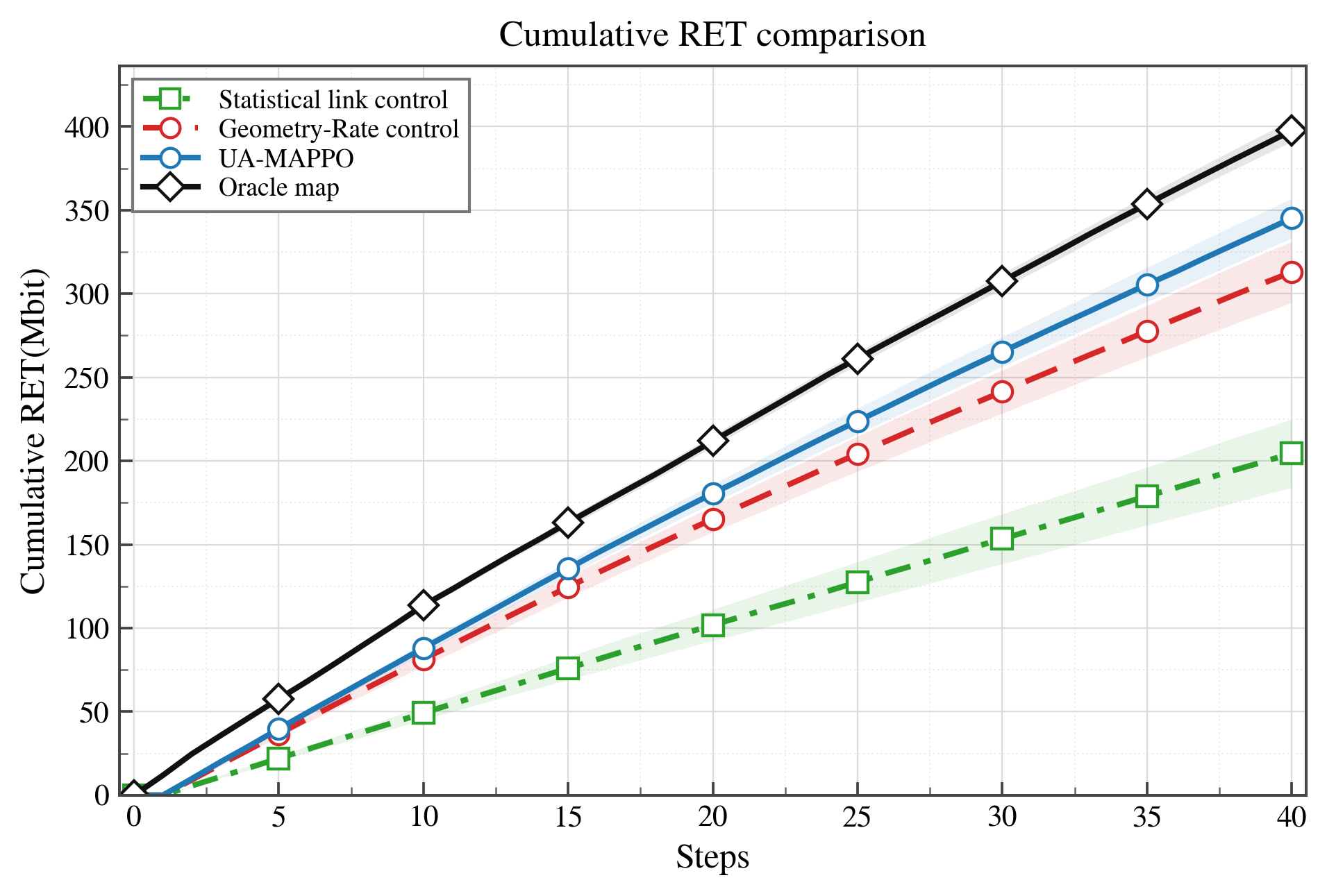}}
\caption{RET comparison over the service horizon.}
\label{fig:ret_compare}
\end{figure}

Fig.~\ref{fig:ret_compare} compares the RET performance of different methods over the service horizon. 
Oracle Map achieves the best performance because it has perfect knowledge of the true low-outage events, and thus serves as an ideal reference. 
Its slight decrease after the early peak is mainly caused by the time-varying service topology and propagation conditions during UAV motion. 
Among the practical methods, UA-MAPPO consistently achieves the highest RET and remains closest to Oracle Map, indicating that the learned reliability map effectively supports reliability-aware service formation.

The performance gain of UA-MAPPO comes from its decision-oriented use of online reliability estimates. 
Under secondary-disaster-affected propagation, links with similar geometry or estimated rates may still exhibit different outage probabilities due to heterogeneous shadowing and composite fading. 
Therefore, Geometry-Rate Control may activate rate-favorable but outage-prone links, while Statistical Link Control cannot track slot-varying reliability changes. 
The RET gap between UA-MAPPO and Geometry-Rate Control further confirms that high estimated rate alone is insufficient for reliable emergency service. 
By updating $s_{i,m}^{(t)}$ from online channel observations and using $\mathbf S^{(t)}$ for service-link selection, UA-MAPPO activates more links consistent with the true low-outage events $\mathcal E_{i,m}^{(t)}$, allowing more realized throughput to contribute to RET. 
These results demonstrate that the proposed framework improves reliable service performance by converting online reliability-map learning into more effective service decisions.

\section{Conclusion}

This paper proposed a reliability-map-guided cooperative UAV control framework for secondary-disaster-affected emergency 
communications. By inferring outage-aware link reliability from channel observations, exploiting the learned map for service 
formation and UAV motion control, the problem was reformulated as a Dec-POMDP and solved by UA-MAPPO method. Simulation results 
verified that the proposed framework improves reliability-map learning, reliable-link selection, and reliable effective 
throughput over representative baselines.

\bibliographystyle{IEEEtran}
\bibliography{uav_emergency_refs}

\end{document}